\documentclass[a4paper,11pt]{article}
\usepackage{pos}
\usepackage{subcaption}

\usepackage{graphicx}
\usepackage{bm}
\usepackage{booktabs}

\definecolor{accent}{HTML}{3B9AB2}
\definecolor{newred}{HTML}{C27D38}

\newcommand{\pjm}{p^{J}_{\mathrm{min}}}
\newcommand{\Teff}{T_{\mathrm{eff}}}

\title{Minijet imprints on QGP electromagnetic emission}

\author[a,b]{Soham Banerjee}
\author*[c]{Mayank Singh}
\author[d]{Charles Gale}
\author[d]{Sangyong Jeon}
\author[e,f]{Daniel Pablos}
\author[c]{Jean-François Paquet}

\affiliation[a]{School of Physical Sciences, National Institute of Science Education and Research,\\ HBNI, Jatni 752050, India}
\affiliation[b]{Homi Bhabha National Institute,\\ Training School Complex, Anushaktinagar, Mumbai 400094, India}
\affiliation[c]{Department of Physics and Astronomy, Vanderbilt University, Nashville, TN 37240, USA}
\affiliation[d]{Department of Physics, McGill University,\\
  3600 University Street, Montreal, QC H3A 2T8, Canada }
\affiliation[e]{Departamento de F\'{\i}sica, Universidad de Oviedo,
Avda. Federico Garc\'{\i}a Lorca 18, 33007 Oviedo, Spain}
\affiliation[f]{Instituto Universitario de Ciencias y Tecnolog\'{\i}as Espaciales de Asturias (ICTEA), Calle de la Independencia 13, 33004 Oviedo, Spain}

\emailAdd{soham.banerjee@niser.ac.in}
\emailAdd{mayank.singh@vanderbilt.edu}
\emailAdd{charles.gale@mcgill.ca}
\emailAdd{sangyong.jeon@mcgill.ca}
\emailAdd{pablosdaniel@uniovi.es}
\emailAdd{jean-francois.paquet@vanderbilt.edu}

\abstract{We study direct photon and dilepton production in a concurrent minijet-hydrodynamics framework. Minijets deposit energy and momentum into the quark-gluon plasma and modify its spacetime evolution, but their effect on the hadronic multiplicity and elliptic flow can largely be absorbed by retuning the shear viscosity and the normalization of the initial energy-momentum tensor. In contrast, electromagnetic probes are emitted throughout the evolution and remain directly sensitive to the underlying spacetime history. We find that the minijet-induced modification of the evolution produces measurable effects in both photon and dilepton observables.}

\FullConference{13th International Conference on Hard and Electromagnetic Probes of High-Energy Nuclear Collisions (HardProbes2026)\\
21-26 June 2026\\
Nashville, Tennessee, USA\\}

\begin{document}
\maketitle

\section{Introduction}
 
The quark-gluon plasma (QGP) produced in relativistic heavy-ion collisions is successfully described by models based on relativistic viscous hydrodynamics~\cite{Heinz:2013th,Gale:2013da}. Semi-hard partons produced in initial hard scatterings also traverse this medium, creating wakes and leaving imprints on it. These partons, produced in back-to-back pairs at intermediate transverse momentum ($Q_s \lesssim p_T \lesssim 20$~GeV), are called minijets. Minijets are far more abundant than very hard jets ($p_T \gtrsim 20$~GeV), so their energy and momentum deposition can significantly modify the evolution of the soft bulk medium.
 
In the concurrent minijet-hydrodynamics framework of Ref.~\cite{Pablos:2022piv}, soft hadronic observables were reproduced over a range of minijet thresholds by retuning the initial normalization and the shear viscosity. Here we study this minijet-modified medium through electromagnetic probes. Photons and dileptons are emitted throughout the evolution and interact only weakly with the medium after production, so they may distinguish scenarios that hadronic observables cannot. This contribution summarizes the main results of Ref.~\cite{Banerjee:2026hlm}, where further details can be found.

\section{Our framework}

The initial energy-momentum distribution is generated with IP-Glasma~\cite{Schenke:2012wb}, which describes the soft bulk medium at scales below $Q_s$. The positions of the binary nucleon-nucleon collisions are recorded, and semihard minijets are generated at these positions with PYTHIA\,8~\cite{Sjostrand:2007gs}, with an acceptance probability. Only hard processes above a minimum transverse momentum threshold $\pjm$, set above $Q_s$, are kept, which reduces the overlap between the semihard production in PYTHIA\,8 and the soft dynamics in IP-Glasma.
 
The bulk medium is evolved with relativistic viscous hydrodynamics using MUSIC~\cite{Schenke:2010nt}, with the minijets coupled concurrently through a source term,
\begin{equation}\label{eq:source}
\nabla_\mu T^{\mu\nu}_{\mathrm{hydro}} = J^\nu, \qquad
J^\nu(x) = \sum_i \frac{\Delta P_i^\nu}{\Delta\tau\,(2\pi)^{3/2}\,\sigma_T^2\,\sigma_\eta\,\tau}
\exp\!\left[-\frac{\Delta x_i^2+\Delta y_i^2}{2\sigma_T^2}-\frac{\Delta\eta_i^2}{2\sigma_\eta^2}\right],
\end{equation}
where $\Delta P_i^\nu$ is the energy-momentum deposited by the $i$-th minijet in a time step $\Delta\tau$, $(\Delta x_i,\Delta y_i,\Delta\eta_i)$ is the distance from the deposition point, and $\sigma_T$, $\sigma_\eta$ are the Gaussian smearing widths. The minijet energy loss is described by the hybrid strong/weak coupling model~\cite{Casalderrey-Solana:2014bpa}.
 
Hadronic rescattering is performed with UrQMD~\cite{Bass:1998ca}, which receives contributions from both the Cooper-Frye particlization of the plasma and the fragmentation of minijet partons that did not fully thermalize. Thermal photons and QGP dileptons are computed on this background using the formalism of Refs.~\cite{Gale:2021emg,Churchill:2023zkk}, and prompt photons are computed with pQCD~\cite{Paquet:2015lta}.

\section{Results}
 
\begin{figure*}[h]
\centering
\begin{subfigure}[t]{0.49\textwidth}
  \centering
  \includegraphics[width=\linewidth]{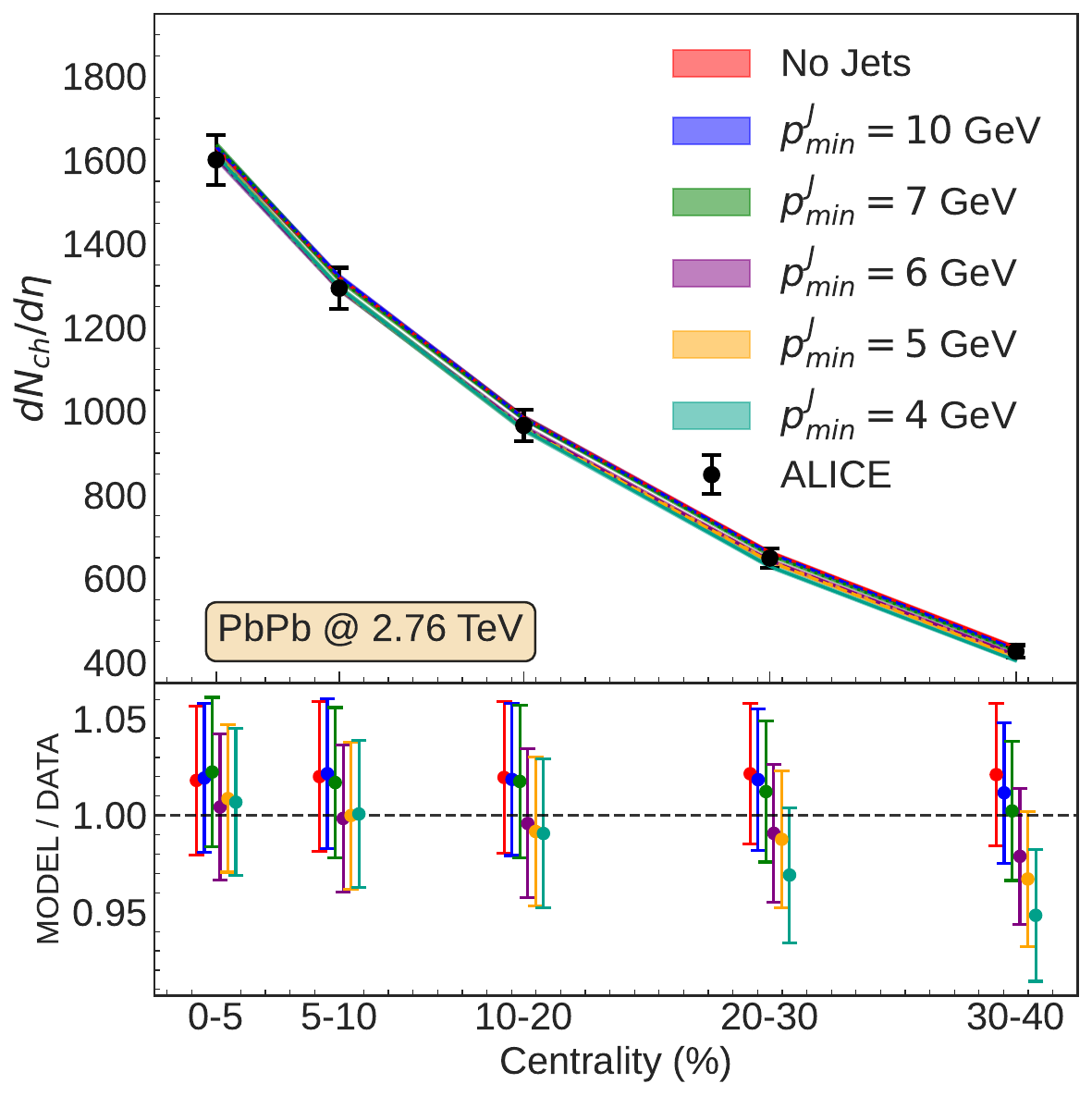}
  \caption{}
  \label{fig:multiplicity}
\end{subfigure}\hfill
\begin{subfigure}[t]{0.49\textwidth}
  \centering
  \includegraphics[width=\linewidth]{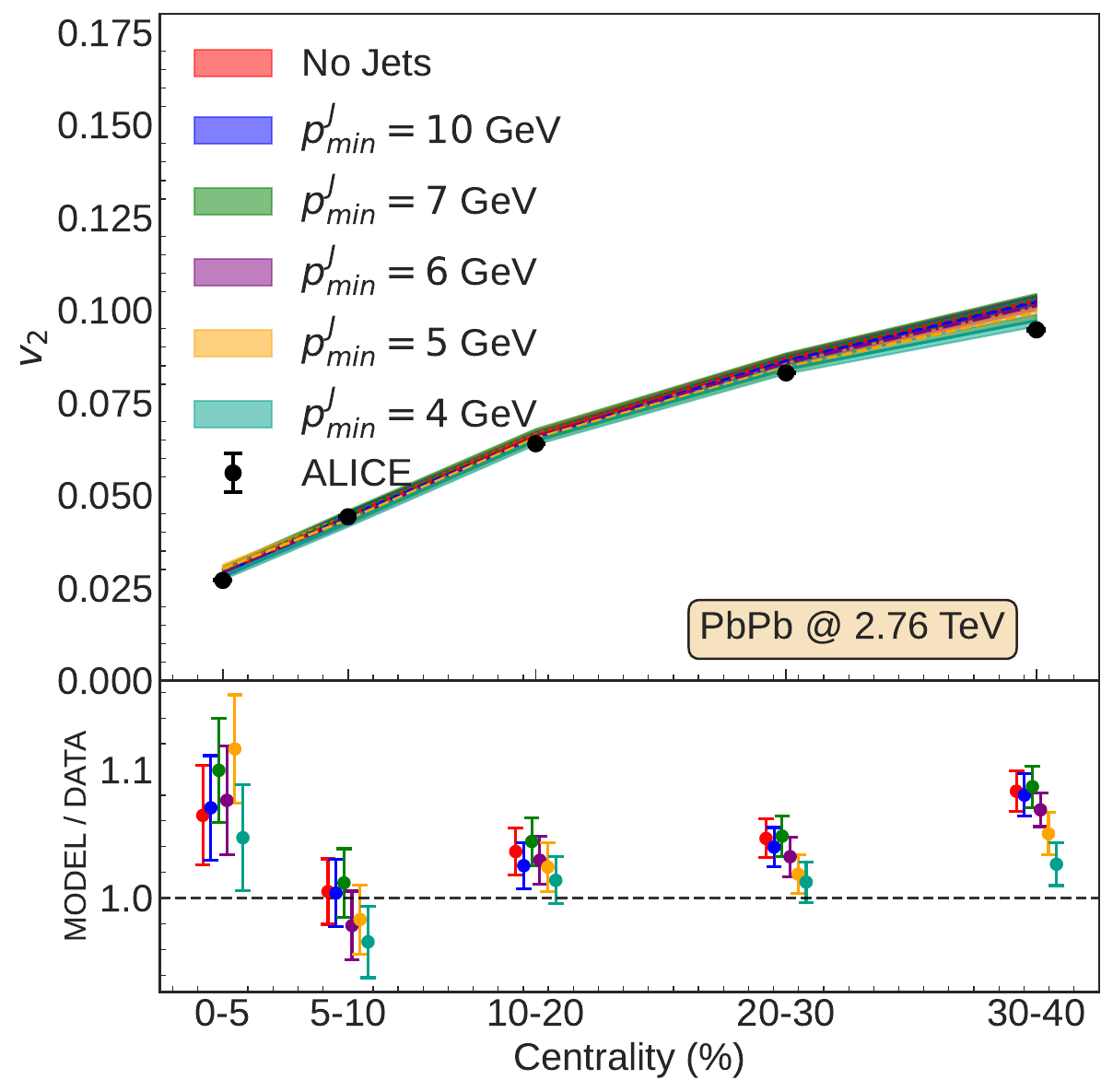}
  \caption{}
  \label{fig:hadronv2}
\end{subfigure}
\caption{Charged particle observables versus centrality in Pb$+$Pb collisions at $\sqrt{s_{NN}}=2.76$~TeV.
(a)~Charged particle multiplicity $dN_{\rm ch}/d\eta$, compared to ALICE data~\cite{ALICE:2010mlf}.
(b)~Charged hadron elliptic flow $v_2$, compared to ALICE data~\cite{ALICE:2011ab}.}
\label{fig:hadrons}
\end{figure*}

Figure~\ref{fig:hadrons} shows the charged-particle multiplicity $dN_{\rm ch}/d\eta$ and the elliptic flow $v_2$ as functions of centrality. All scenarios, with and without minijets, describe the data once the initial energy-momentum normalization $s_{\rm factor}$ and the shear viscosity $\eta/s$ are retuned in each case. The tuned values are listed in Table~\ref{tab:params}. Both parameters decrease monotonically with decreasing $\pjm$. The $s_{\rm factor}$ decreases because the minijets cause additional entropy production, and $\eta/s$ decreases to compensate for the randomly oriented minijet deposition, which reduces the momentum anisotropy. The hadronic observables considered here are determined late in the evolution and therefore cannot distinguish between the scenarios, despite a factor of ${\sim}\,2.5$ variation in $\eta/s$. The case $\pjm=4$~GeV likely double counts semihard partons and is included as an upper bound on the effect of minijets.

\begin{table}[h]
\centering
\footnotesize
\caption{Initial energy-momentum normalization $s_{\mathrm{factor}}$ and shear viscosity over entropy density $\eta/s$ for each minijet scenario in Pb$+$Pb collisions at $\sqrt{s_{\rm NN}}=2.76$~TeV.}
\label{tab:params}
\begin{tabular}{lcccccc}
\toprule
$\pjm$ (GeV)          & No jets & 10 & 7 & 6 & 5 & 4 \\
\midrule
$s_{\mathrm{factor}}$ & 0.260 & 0.244 & 0.224 & 0.200 & 0.170 & 0.120 \\
$\eta/s$              & 0.135 & 0.125 & 0.100 & 0.095 & 0.085 & 0.055 \\
\bottomrule
\end{tabular}
\end{table}

Unlike hadronic observables, electromagnetic probes are emitted throughout the evolution. Since the minijets change how the medium evolves in space and time, the photon and dilepton observables can distinguish scenarios that the hadronic observables do not.

\begin{figure*}[h]
\centering
\begin{subfigure}[t]{0.49\textwidth}
  \centering
  \includegraphics[width=\linewidth]{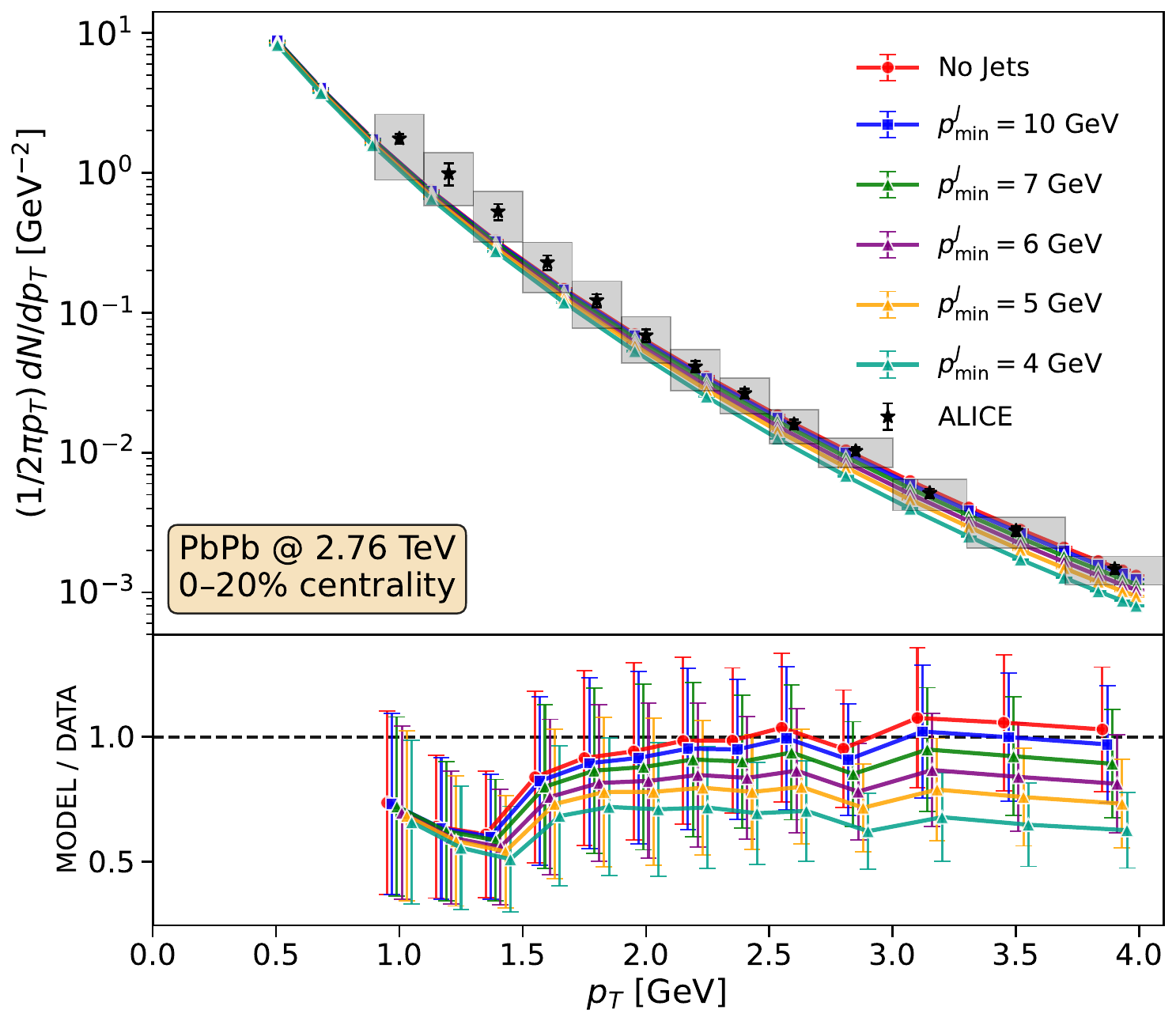}
  \caption{}
  \label{fig:photonspectra020}
\end{subfigure}\hfill
\begin{subfigure}[t]{0.49\textwidth}
  \centering
  \includegraphics[width=\linewidth]{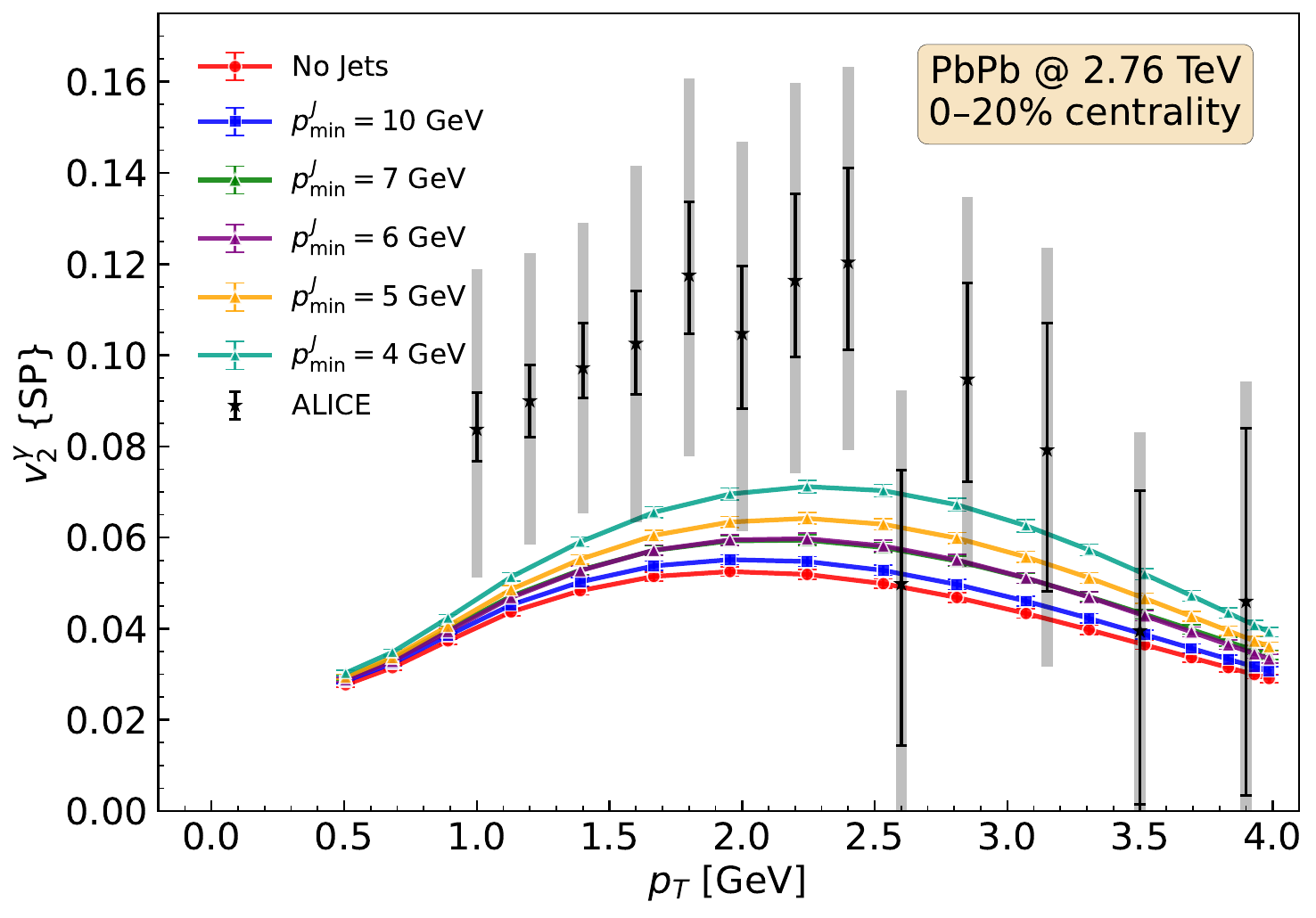}
  \caption{}
  \label{fig:photonv2020}
\end{subfigure}
\caption{Direct photon observables in 0-20\% central Pb$+$Pb collisions at $\sqrt{s_{NN}}=2.76$~TeV.
(a)~Transverse momentum spectrum compared to ALICE data~\cite{ALICE:2015xmh}; the model to data ratio is shown in the lower panel.
(b)~Elliptic flow $v_2^\gamma\{\mathrm{SP}\}$ versus $p_T$ compared to ALICE data~\cite{ALICE:2018dti}.}
\label{fig:photon020}
\end{figure*}

Figure~\ref{fig:photon020}(a) shows the direct photon spectrum in 0-20\% central collisions, compared to ALICE data~\cite{ALICE:2015xmh}. Decreasing $\pjm$ gives a softer spectrum, since the smaller $s_{\rm factor}$ lowers the early-time temperature of the medium. The separation grows toward high $p_T$, where early-time emission is most prominent, while at low $p_T$ the spectra converge.
 
Figure~\ref{fig:photon020}(b) shows the direct photon elliptic flow $v_2^\gamma\{\mathrm{SP}\}$ compared to ALICE data~\cite{ALICE:2018dti}. The ordering of the hadronic tuning carries over to the photons: smaller $\eta/s$ gives a larger photon $v_2$.

\begin{figure*}[h]
\centering
\begin{subfigure}[t]{0.49\textwidth}
  \centering
  \includegraphics[width=\linewidth]{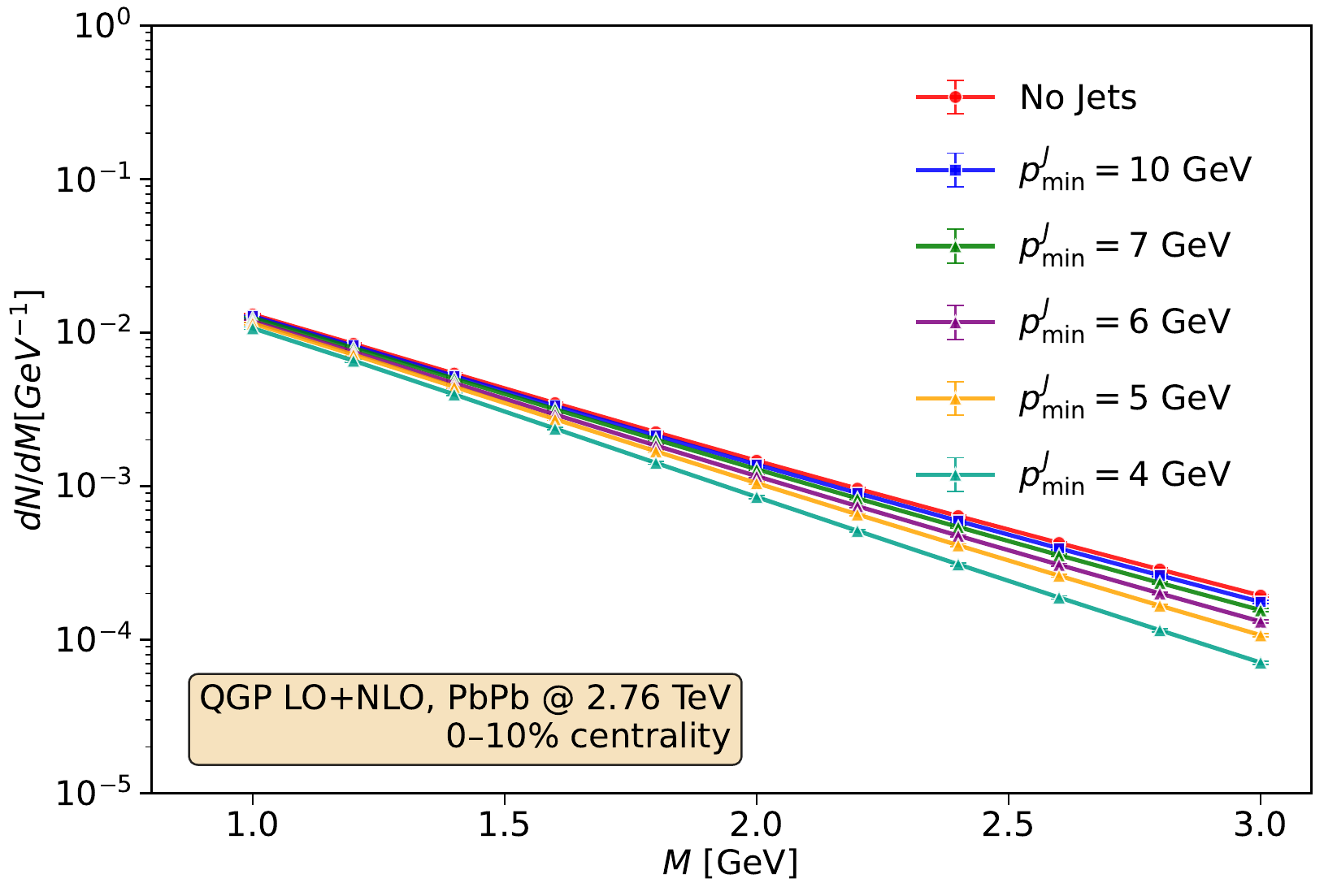}
  \caption{}
  \label{fig:dileptonspectra}
\end{subfigure}\hfill
\begin{subfigure}[t]{0.49\textwidth}
  \centering
  \includegraphics[width=\linewidth]{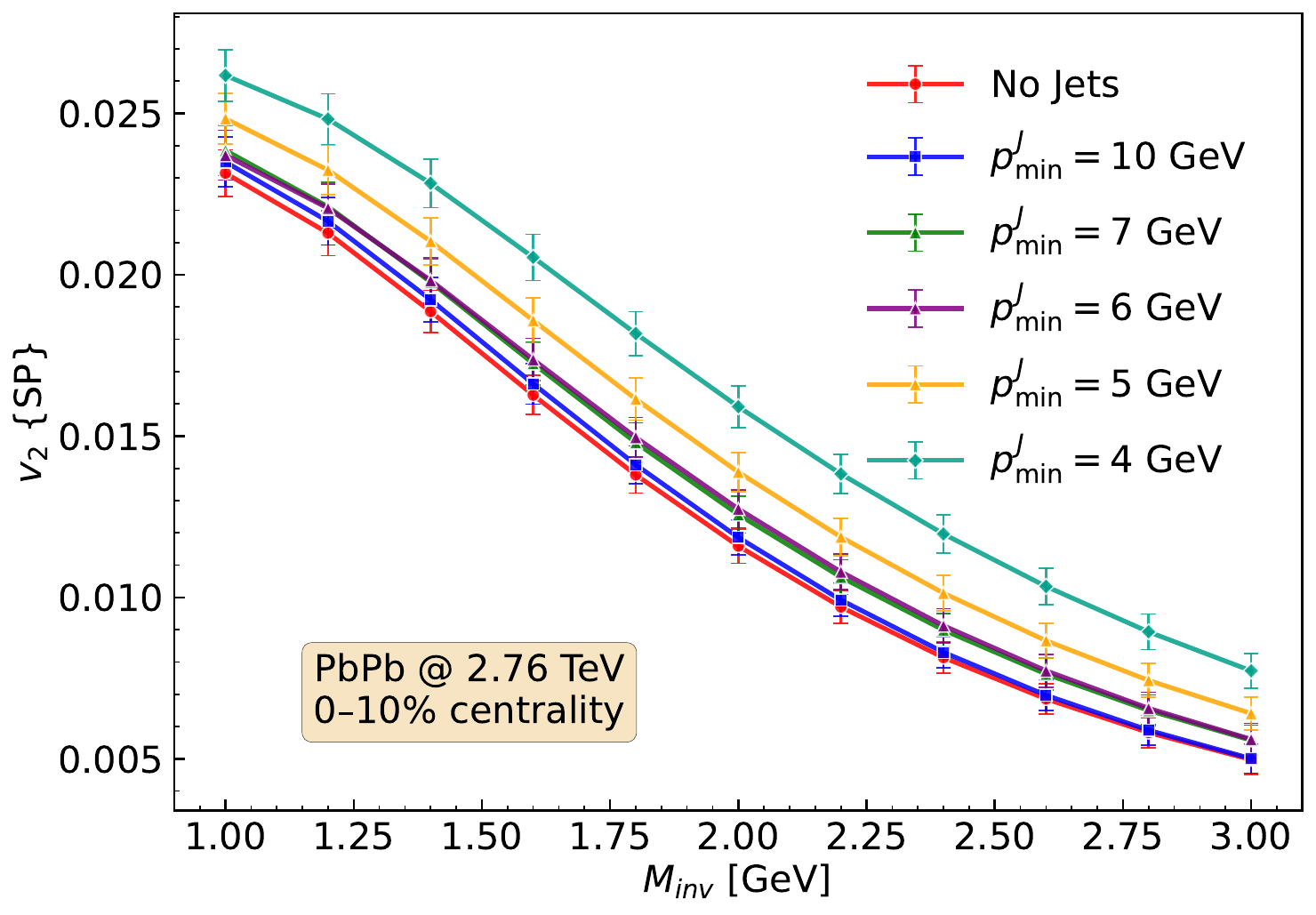}
  \caption{}
  \label{fig:dileptonv2}
\end{subfigure}
\caption{Dilepton observables in 0-10\% central Pb$+$Pb collisions at $\sqrt{s_{NN}}=2.76$~TeV, for the same six scenarios.
(a)~Invariant mass spectrum $dN/dM$ from the QGP LO+NLO channel.
(b)~Elliptic flow $v_2\{\mathrm{SP}\}$ versus invariant mass $M$.
Uncertainties shown on the theoretical curves are statistical.}
\label{fig:dilepton}
\end{figure*}

Figure~\ref{fig:dilepton}(a) shows the dilepton invariant mass spectrum in 0-10\% central collisions, from the QGP LO+NLO channel only. In the intermediate mass region, the yield decreases with decreasing $\pjm$, reflecting the cooler early medium. The dilepton $v_2$ in Fig.~\ref{fig:dilepton}(b) follows the same ordering as the photon $v_2$: lower $\pjm$ gives a larger $v_2$.
 
\begin{figure}[h]
\centering
\includegraphics[width=0.5\columnwidth]{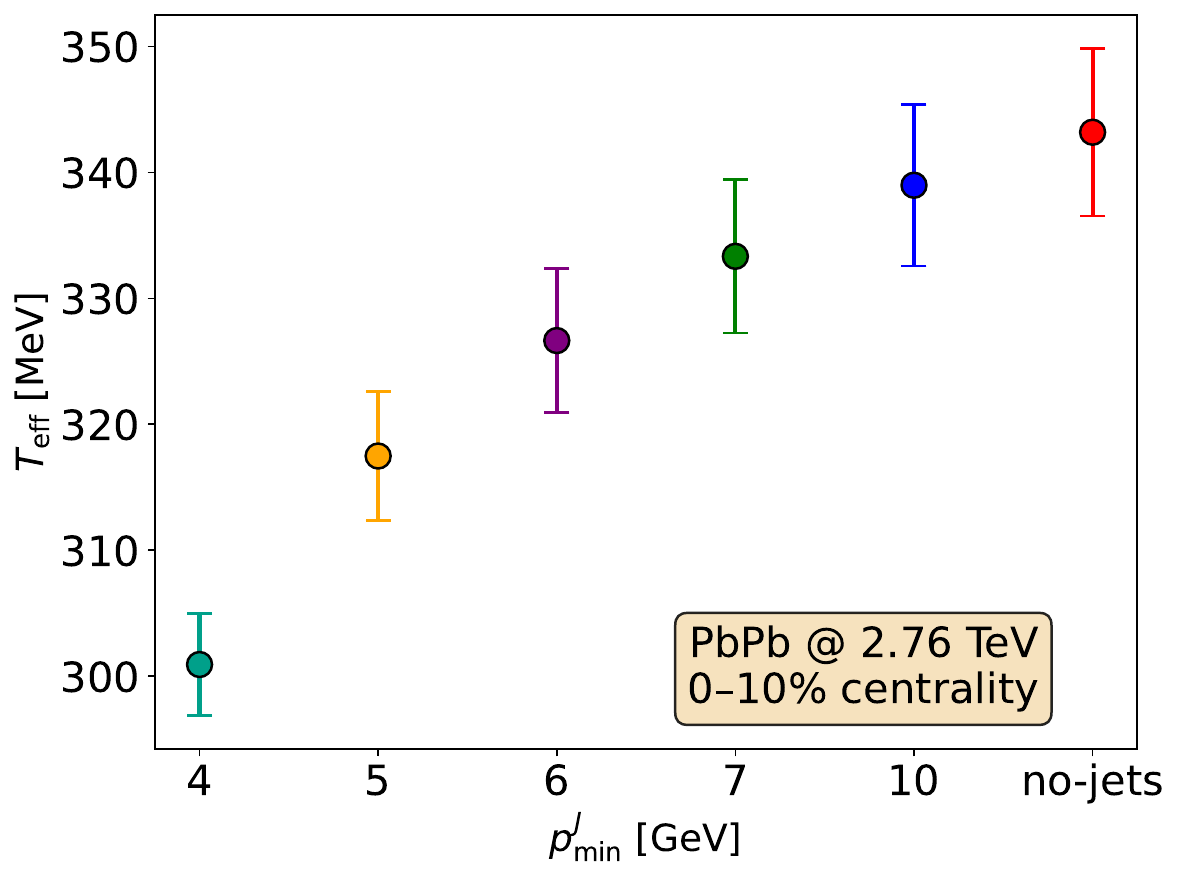}
\caption{Effective temperature $\Teff$ extracted from a fit to the intermediate mass dilepton spectrum in 0-10\% centrality, as a function of $\pjm$.}
\label{fig:Teff}
\end{figure}

Figure~\ref{fig:Teff} shows that the effective temperature $\Teff$ decreases from $\approx 345$~MeV without minijets to $\approx 300$~MeV for $\pjm = 4$~GeV, a spread of about 45~MeV, so the $\Teff$ extracted from the dilepton spectrum is sensitive to the scenario.
 
Taken together, photons and dileptons show that scenarios that are degenerate in hadronic observables have measurably different spacetime histories.

\section{Discussion and outlook}
 
We studied direct photons and dileptons in a concurrent minijet-hydrodynamics framework, varying the minijet threshold from $\pjm=10$~GeV down to $4$~GeV and including a no-jets baseline. Each of the six scenarios was calibrated to the same charged-hadron multiplicity and elliptic flow, which required retuning $s_{\rm factor}$ and $\eta/s$. Electromagnetic probes can lift this degeneracy. Lowering $\pjm$ decreases the thermal photon yield and raises the photon $v_2$, although current ALICE uncertainties encompass all scenarios. The intermediate-mass dilepton yield decreases monotonically, and the effective temperature $\Teff$ drops by ${\sim}\,45$~MeV from the no-jets baseline to $\pjm=4$~GeV. A spacetime decomposition of the photon emission~\cite{Banerjee:2026hlm} shows that the differences originate in the early, hot stage of the evolution, which dominates electromagnetic emission but is invisible to hadrons that freeze out at late times.
 
Several extensions follow naturally. Photons produced by the interaction of minijets with the medium are not included here. Heavy-flavor observables and dilepton polarization should also respond to the minijet-modified background. Finally, treating $\pjm$ as an additional parameter in a global Bayesian analysis, together with electromagnetic and hard probes, would test how minijets affect the extracted QGP transport properties.

\section*{Acknowledgments}

The computations in this work were performed on the VIKRAM HPC cluster at NISER, Bhubaneswar. S.B. acknowledges financial support from the Department of Atomic Energy (DAE), Government of India. M.S. and J.-F.P. are supported by the U.S. Department of Energy, Office of Science under Award Number DE-SC-0024347 and by Vanderbilt University. D.P. is supported by the Spanish Ram\'on y Cajal fellowship RYC2023-044989-I. This work was supported in part by the Natural Sciences and Engineering Research Council of Canada (NSERC) [SAPIN-2026-00047 (C.G.) and SAPIN-2024-00026 (S.J.)]. This research used resources of the National Energy Research Scientific Computing Center (NERSC), a U.S. Department of Energy Office of Science User Facility operated under Contract No. DE-AC02-05CH11231.

\end{document}